# Multimodal Characterization of Interfacial Niobium Silicide in Niobium Superconducting Quantum Devices

Dominic P. Goronzy,[†1] Mitchell J. Walker,[†1] Peter G. Lim,[2] André Vallières,[2,3] David A. Garcia-Wetten,[1] Carlos G. Torres-Castanedo,[1] Celeo D. Matute Diaz,[1] Anthony McFadden,[4] Paul Masih Das,[1] Nikolay Zhelev,[5,6,7,8,9] Michael J. Bedzyk,[1,8] Jens Koch,[8,9] Vinayak P. Dravid,[1,10] and Mark C. Hersam [1,11,12,*]

*[1]Department of Materials Science and Engineering, Northwestern University, Evanston, IL 60208, USA*

*[2]Applied Physics Graduate Program, Northwestern University, Evanston, IL 60208, USA*

*[3]Fermi National Accelerator Laboratory, Batavia, IL 60510, USA*

*[4]National Institute of Standards and Technology, Boulder, CO 80305, USA*

*[5]Department of Physics, University of Oregon, Eugene, OR 97403, USA*

*[6]Materials Science Institute, University of Oregon, Eugene, OR 97403, USA*

*[7]Oregon Center for Optical, Molecular, and Quantum Science, Eugene, OR 97403, USA*

*[8]Department of Physics and Astronomy, Northwestern University, Evanston, IL 60208, USA*

*[9]Center for Applied Physics and Superconducting Technologies, Northwestern University, Evanston, IL 60208, USA*

*[10]Northwestern University Atomic and Nanoscale Characterization Experimental Center (NUANCE), Northwestern University, Evanston, IL 60208, USA*

*[11]Department of Chemistry, Northwestern University, Evanston, IL 60208, USA*

*[12]Department of Electrical and Computer Engineering, Northwestern University, Evanston, IL 60208, USA*

*†Contributed equally*

**Corresponding author: M.C.H. (m-hersam@northwestern.edu)*

## Abstract

As superconducting quantum devices approach coherence limits, elucidation of the microscopic origins of decoherence has become increasingly critical. Among the many superconducting materials and substrates under consideration for quantum computing applications, niobium (Nb) thin films on silicon (Si) substrates have gained significant traction due to the relatively high superconducting transition temperature of Nb and the vast knowledge of Si processing that can be leveraged from the microelectronics industry. However, the Nb/Si buried interfaces are susceptible to interdiffusion, leading to the formation of niobium silicides whose impact on superconducting quantum device performance remains underexplored. Here, we utilize multimodal materials characterization to investigate the evolution of the Nb/Si interface under controlled thermal treatments. Most prominently, scanning transmission electron microscopy and X-ray diffraction reveal a bilayer silicide region that thickens with annealing and ultimately develops $NbSi_2$ crystallites. Despite these substantial interfacial transformations, coplanar waveguide resonators exhibit negligible changes in power-independent microwave loss and only modest increases in two-level system loss at the most extreme annealing conditions. Overall, these results demonstrate that interfacial silicide formation does not constitute a dominant source of microwave loss in Nb superconducting devices, thus informing the development of fabrication strategies that incorporate elevated-temperature processing without compromising quantum coherence.

## Introduction

Superconducting niobium (Nb) thin films are foundational materials for quantum information science (QIS) due to their many favorable properties, including a relatively high superconducting transition temperature, low intrinsic bulk microwave dissipation, and compatibility with scalable microfabrication processing.[1-6] Capacitors, readout resonators, interconnects, and other superconducting circuit elements used in QIS applications routinely employ sputtered Nb on high-resistivity silicon (Si) substrates, leveraging well-developed lithographic workflows from the microelectronics industry.[1,2] However, while superconducting quantum coherence has improved significantly in recent years, microwave losses originating at surfaces and buried interfaces have become dominant limitations to further gains in quantum device performance.[7-9] In particular, metal–air (MA), metal–substrate (MS), and substrate–air (SA) interfaces host defects and amorphous dielectric regions with large electric-field participation that are sources of dissipation as a result of undesirable two-level systems (TLSs).[10-12]

At the MA interface, the native niobium oxide, predominantly $Nb_2O_5$ with suboxides near the metal, has been repeatedly implicated as a principal cause of microwave dissipation.[11,13-17] In parallel, the buried Nb/Si MS interface is less accessible experimentally but potentially more important given the high participation ratio arising from the high dielectric constant of the substrate.[18-21] Of high relevance to the MS interface, Nb and Si form a rich family of intermetallic silicides whose stoichiometry and crystal structure depend strongly on temperature, film thickness, and diffusion kinetics.[22-25] Indeed, previous studies have sought to identify and characterize the silicide that forms at the Nb/Si interface in QIS devices, which is typically an amorphous intermixing layer.[26-28] Furthermore, it has been demonstrated that elevated-temperature processing can further drive interdiffusion at this interface.[27] The consequences of this interdiffusion has become increasingly relevant as high-temperature processing of Nb films provides a promising avenue for improved performance through changes in the bulk film properties and/or removal of surface oxides.[14,29] The recent emergence of tantalum (Ta) as a capping layer for Nb or an additional superconducting material in quantum devices has also heightened interest in high-temperature buried interface interdiffusion since Ta must be deposited at elevated temperatures to obtain the preferred superconducting α-phase.[13,30]

Despite its growing importance, the role of the buried silicide interface on quantum device performance and the microscopic mechanisms driving specific loss channels remains underexplored, highlighting the need for a systematic, atomic-scale study that correlates processing-driven silicide formation with microwave loss properties in quantum devices. Specifically, key open issues include: (1) whether silicide formation at the buried Nb/Si interface produces alternate phases that act as pair-breaking or dissipative centers; (2) if amorphous or crystalline silicide layers host TLSs or otherwise increase field-participating microwave loss; (3) what are realistic fabrication temperatures and annealing protocols that can be implemented in superconducting quantum device processing without materially degrading device performance.

Here, we address these unresolved issues by combining atomic-scale structural and compositional probes with superconducting microwave device characterization. Specifically, we subject sputtered Nb films on Si substrates to controlled high-temperature treatments, including post-deposition anneals and elevated-temperature deposition. To determine the thickness, structure, and composition of the resulting interfacial silicide layers, we perform scanning transmission electron microscopy (STEM), energy-dispersive X-ray spectroscopy (EDS), X-ray diffraction (XRD), and time-of-flight secondary ion mass spectrometry (ToF-SIMS). Complementary measurements of coplanar waveguide (CPW) resonator microwave losses provide a direct link between materials evolution at the buried interface and device-level dissipation. By elucidating the effects of thermal treatments on the Nb/Si interface and associated microwave loss channels, this work will inform the development of elevated-temperature processing conditions that are compatible with high-coherence superconducting quantum devices.

## Results and Discussion

To interrogate the formation and composition of the Nb/Si intermixing layer at the metal-substrate interface, we deposited ~170 nm thick Nb films on Si(100) substrates by DC sputter deposition at room temperature (see details in Methods) and subsequently annealed the films *in situ* prior to any atmospheric exposure. These anneals were performed at 400°C (as measured by a thermocouple on the substrate platen) in ultrahigh vacuum (UHV) with a base pressure below 1 x $10^{-9}$ Torr. Three annealing times were examined: 0.5 hours (hr), 3 hr, and 6 hr. In addition, we prepared Nb films deposited at 400°C that received no subsequent annealing.

Scanning transmission electron microscopy (STEM) was used to characterize the buried Nb/Si interface and examine the evolution of silicide intermixing with annealing time (**Figure 1**). Consistent with our previous report, in a control film deposited at room temperature and without annealing, a ~2 nm intermixing layer at the metal-substrate interface was observed.[26] In the 0.5 hr annealed film, the intermixing region expanded to ~7 nm and was found to consist of two distinct layers with similar thicknesses. These two layers have distinct contrast in the STEM images, which suggests differences in stoichiometry that we refer to as $Nb_xSi_y$ for the bottom layer and $Nb_zSi_w$ for the top layer (quantitative assessment of the composition of each layer will be discussed further below). After a 3 hr anneal, the intermixing region has expanded significantly to an approximate thickness of 33 nm. While there are still two distinct layers, their evolution is considerably different. Specifically, the top silicide layer (located on the Nb side of the interface) has grown to a thickness of ~7 nm, whereas the bottom silicide layer (located on the Si side of the interface) has grown to a thickness of ~26 nm. The differences between the 3 hr annealed condition and the 6 hr annealed condition are less pronounced. Specifically, the thickness of the bottom layer has expanded from ~26 nm to ~30 nm, but the thickness of the top silicide layer remains nominally unchanged, suggesting different interdiffusion dynamics in the two silicide layers. Lastly, the intermixing region for the 400°C deposited condition is relatively similar to that of the 0.5 hr annealing condition, with the top and bottom silicide layers both having a thickness of ~5 nm.

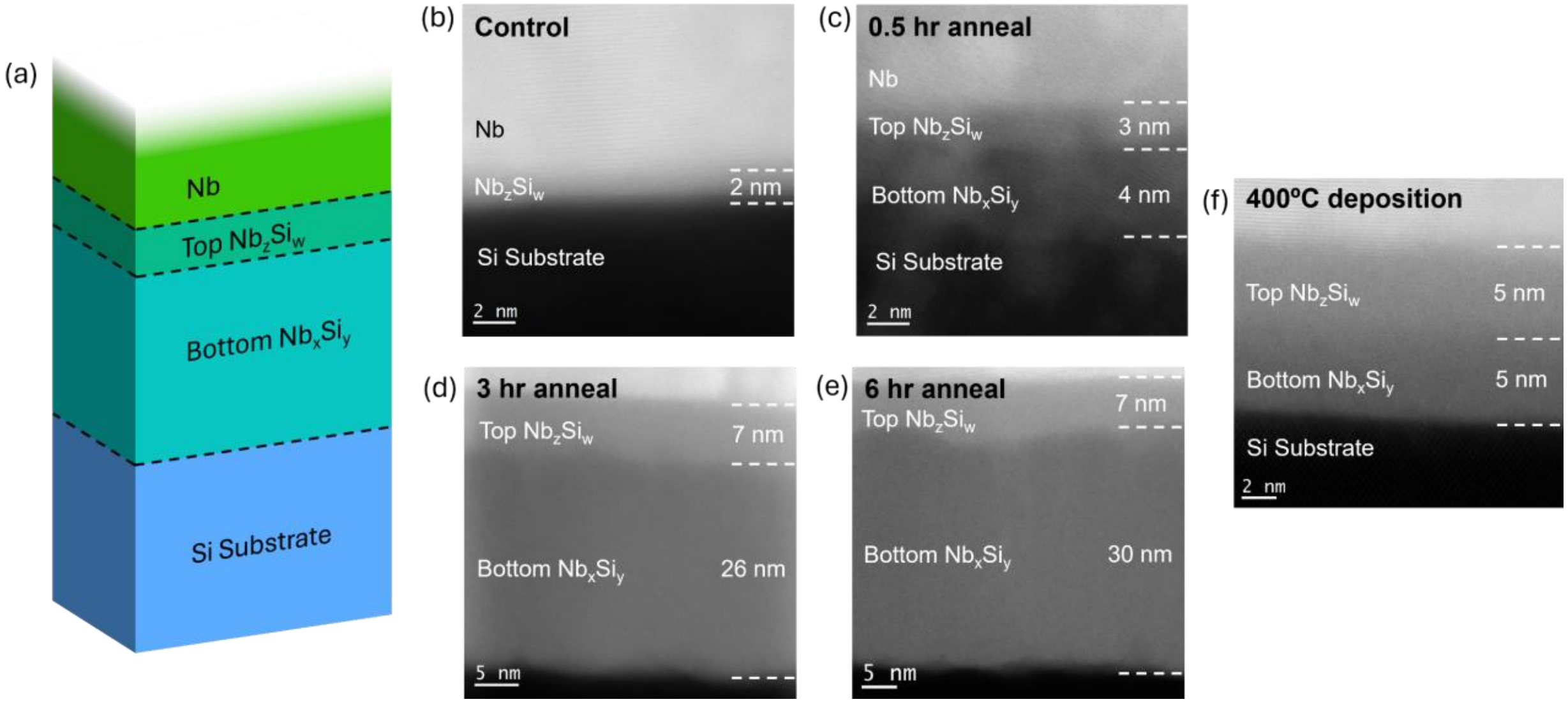

**Figure 1:** (a) Schematic of the bilayer silicide interface formed between the Si substrate and the Nb thin film. High-angle annular dark-field scanning transmission electron microscopy images of the Nb/Si interface for the different conditions: (b) control, (c) 0.5 hr anneal, (d) 3 hr anneal, (e) 6 hr anneal, and (f) deposited at 400ºC. All sample conditions exhibit a bilayer silicide structure, except the room-temperature deposited and unannealed control. Dashed lines indicate approximate interface boundaries.

With increasing annealing times, the Nb thickness decreases, while the total thickness of the film increases, accounting for the combination of all Nb and silicide layers (**Table S1**). This observation suggests that the growth of the silicide intermixing region extends into both the Nb layer and the Si substrate. However, the fact that the Nb metal layer thickness remains relatively constant between the 3 hr and 6 hr anneals implies that the bottom silicide layer grows primarily into the Si substrate. Additionally, STEM images of the native Nb oxide at the metal-air interface show that its thickness remains constant, at 2-4 nm, regardless of deposition or annealing conditions, indicating that changes at the metal-substrate interface have not significantly affected the metal-air interface or how the top surface oxide forms upon ambient exposure. The presence and growth of the bilayer Nb/Si interface are also confirmed by ToF-SIMS (**Figure S1**), which indicates two distinct regions upon depth profiling of the metal-substrate interface in the annealed samples with these distinct regions expanding with increasing annealing time.

To further characterize the composition of the intermixing layers, we performed EDS measurements, as shown in **Figure 2** and **Figure S2**. The control sample condition shows a gradient composition across the interface with an average 55%:45% Nb:Si atomic percent ratio, which is consistent with our previously reported findings.[26] For the annealed samples, the composition of the bottom silicide layer appears to be significantly more uniform with an approximate Nb:Si ratio of 1:5. On the other hand, the top layer still has a gradient composition, but it is much more Si-rich than in the control, with an average composition of approximately 1:2

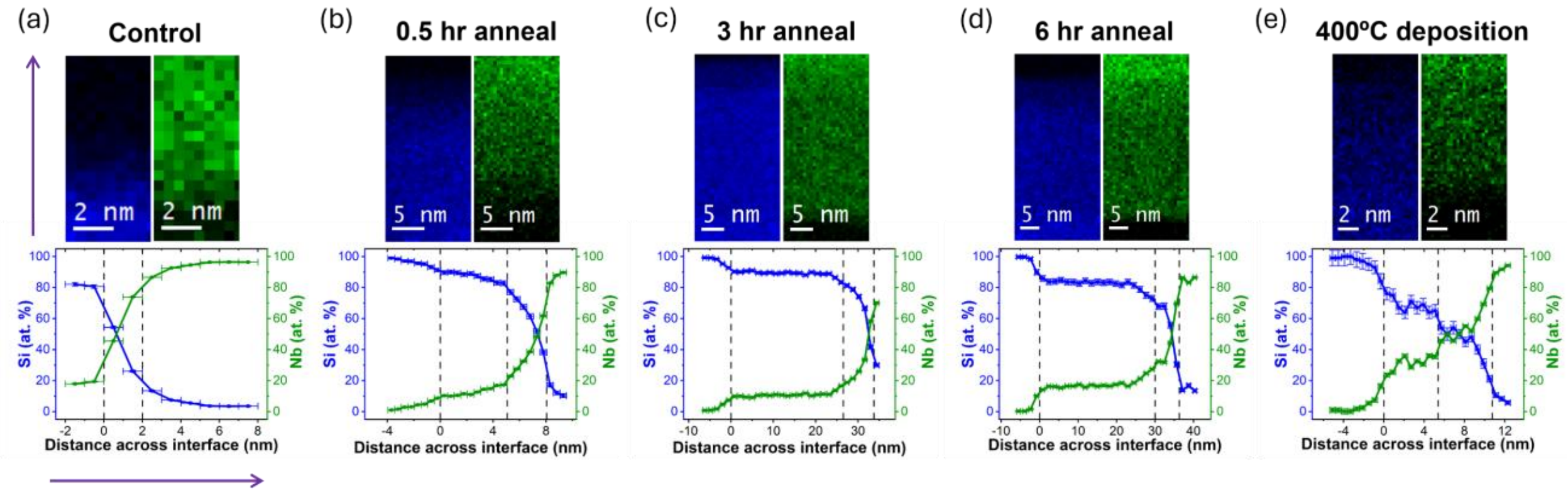

**Figure 2:** Energy-dispersive X-ray spectroscopy maps (top) with extracted composition profiles (bottom), showing the distribution of Si (blue) and Nb (green) at the interface for each sample condition: (a) control, (b) 0.5 hr anneal, (c) 3 hr anneal, (d) 6 hr anneal, and (e) deposited at 400ºC. Profiles are shown moving from the Si substrate through the silicide layers and into Nb film from left to right, with dashed lines indicating boundaries between layers. The Si substrate/silicide interface is set at 0 nm.

Nb:Si. The intermixing region of the 400°C deposited condition appears to have different features, with both layers having a more uniform composition than a gradient composition. The top layer is similar to the control, with an approximate 1:1 Nb:Si but slightly Nb-rich composition, while the bottom layer is more in line with a 1:2 Nb:Si composition.

STEM further reveals the formation of crystallites in the bottom silicide layer for the 6 hr and 3 hr annealed samples (**Figures 3a-b**). The fast Fourier transform (FFT) pattern of the bottom layer for the 400°C deposited condition shows a largely amorphous material (**Figure 3c**). Additionally, the FFT patterns of the other layers and samples show no evidence of crystalline features (**Figure S3**). Grazing incidence X-ray diffraction (GIXRD) also presents evidence of new crystalline features in the 6 hr and 3 hr annealed samples, which are not present in the other conditions (**Figure 3d**). Both the observed GIXRD patterns (**Figure 3e**) and the FFT patterns (**Figure S4**) match the indices of $NbSi_2$ ($P6_222$ crystal structure).[31] It should be noted that the 400°C deposited condition does not have a prominent Nb(110) peak in the GIXRD pattern.

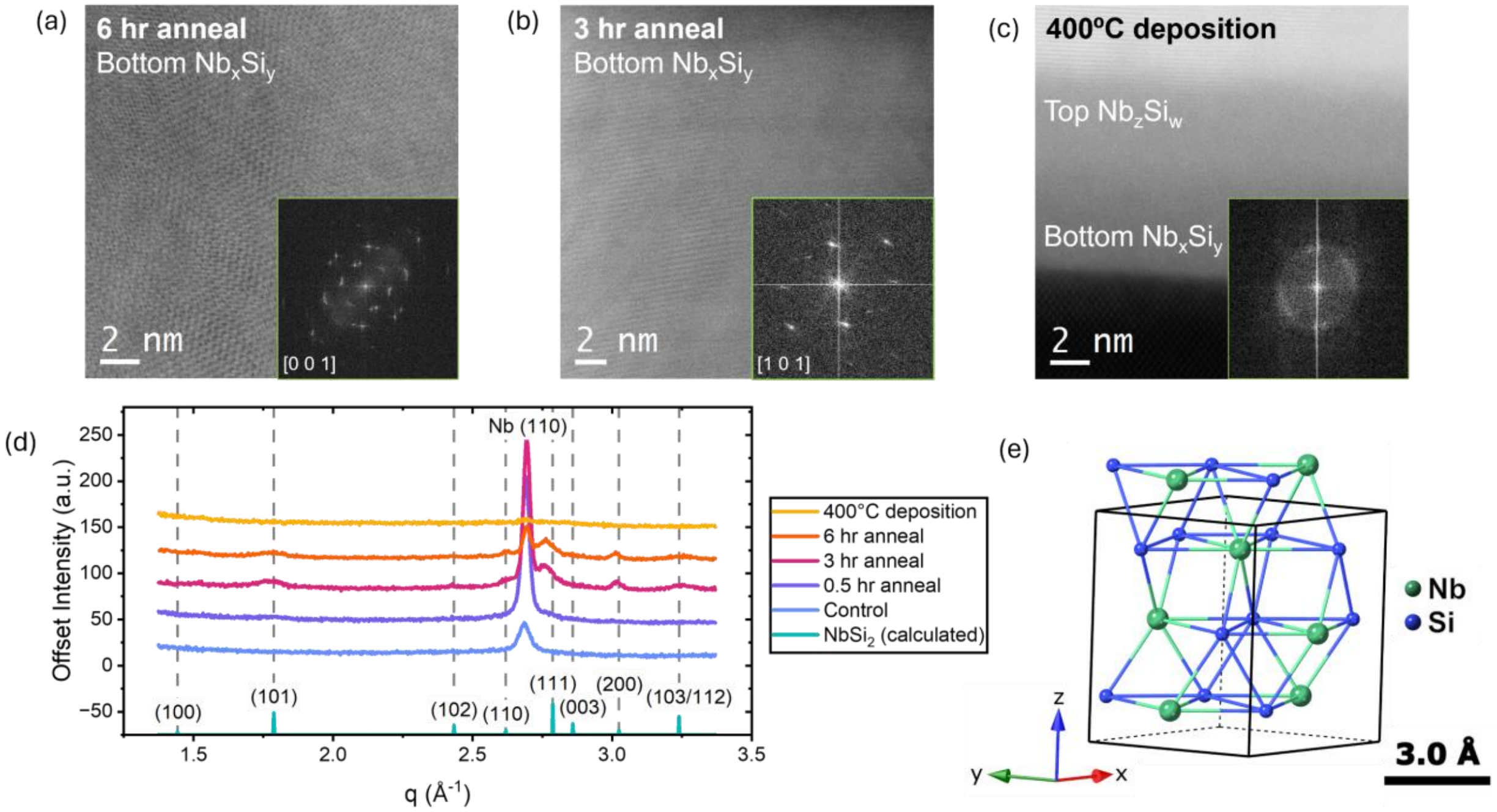

**Figure 3:** Scanning transmission electron microscopy images of (a) the bottom silicide layer in the 6 hr anneal condition, (b) the bottom silicide layer in the 3 hr anneal condition, and (c) both silicide layers in the 400ºC deposited condition, with inset Fast Fourier transform patterns, indicating the presence of crystalline formations. (d) Grazing incidence X-ray diffraction of all conditions with dashed vertical lines indicating the calculated peak positions (teal) of a (e) $NbSi_2$ hexagonal crystal structure.

To explore additional effects of the thermal treatments on the Nb films, we performed further materials characterization of the surface and bulk of the Nb. **Figure 4** shows 2 µm x 2 µm atomic force microscopy (AFM) micrographs for the five film conditions. Additional scan area sizes are presented in **Figure S5**. The AFM images of the control Nb film exhibit a granular morphology with elongated, randomly oriented grains and a root mean square (RMS) roughness less than 1 nm. These characteristics are consistent with previous observations of similar Nb-on-Si films.[32] The post-deposition annealed films show the emergence of new particulate structures on the surface, as indicated by the high-intensity protrusions in the AFM images. To better understand these changes in surface morphology, we analyzed both the RMS roughness (high-frequency component of the surface morphology) and the RMS waviness (low-frequency component) of the films, as presented in **Figure S6** and **Table S2**. This analysis shows that for the 0.5 hr and 3 hr annealed films, the roughness increases to the range of 1-2 nm, but the waviness remains nominally similar to the control (less than 0.5 nm), consistent with the emergence of these new particulate structures. For the 6 hr annealed film, we instead observe increases in both the roughness and the waviness, both now above 2 nm, indicating further changes in the film morphology during the longest annealing process. In comparison, the film deposited at 400°C shows a surface morphology similar to that of the control film, albeit with increased grain size, consistent with the elevated growth temperature, and no particulate structures. It should be noted that these changes in surface morphology and roughness do not lead to substantive changes in the thickness of the native oxide layer, as discussed above and shown in **Table S1**.

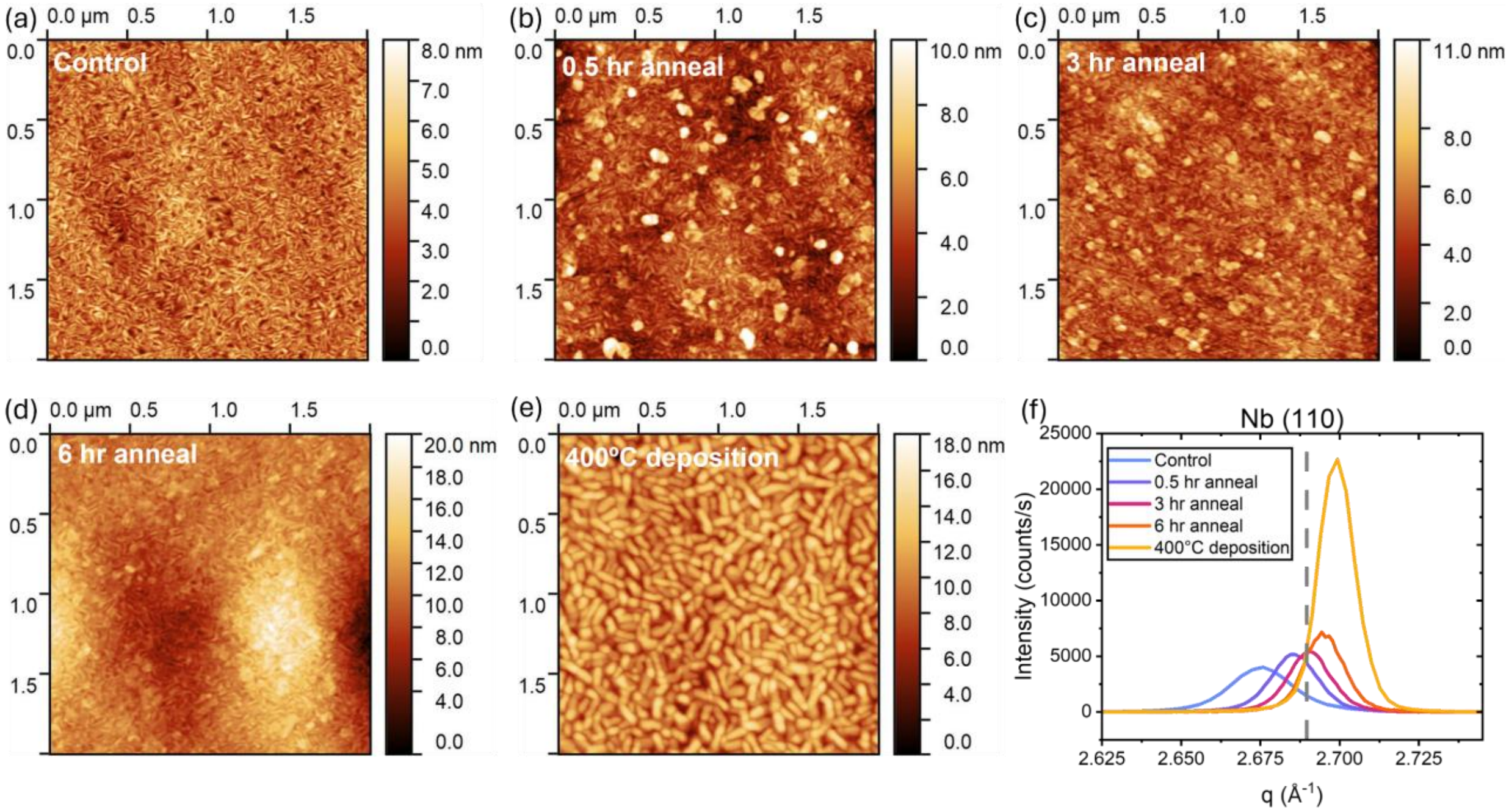

**Figure 4:** Atomic force microscopy micrographs of the (a) control, (b) 0.5 hr anneal, (c) 3 hr anneal, (d) 6 hr anneal, and (e) 400ºC deposited samples. (f) X-ray diffraction pattern for all five conditions highlights the Nb (110) peak. The dashed vertical line indicates the lattice constant corresponding to bulk Nb.

Additionally, to elucidate structural changes to the bulk of the Nb film, we present specular XRD results in **Figure 4f** and **Figure S7**. The XRD patterns show a control film with tensile strain relative to the bulk Nb lattice constant, consistent with our previous results.[33] Annealing shifts the Nb(110) peak towards higher scattering vector $q$, associated with relaxation to the bulk lattice constant, and eventual transition into a region of compressive strain. The 400°C deposited sample condition already exhibits compressive strain as-deposited. These results are consistent for both the Nb(110) and Nb(220) peaks. Furthermore, the rocking curves for these respective peaks exhibit a narrowing of the full width at half maximum (FWHM) with progressive annealing treatments, with the 400°C deposited condition indicating the highest degree of crystallinity, in line with the increased grain size observed in AFM (**Figure S7**).

To complete the materials characterization of these samples, we measured the superconducting critical temperature ($T_c$) of each Nb film using a physical properties measurement system (PPMS). The annealing processes result in a mild $T_c$ depression of 100-150 mK in comparison to the control, which could be indicative of Si atoms diffusing into interstitial sites in the Nb film, although we do not observe an associated increase in the transition width (**Figure S8**). No clear trend is evident between the annealing time and $T_c$ depression, and the $T_c$ of the control and the 400°C deposited samples were nominally the same.

Based on this set of materials characterization, we find that thermal treatment of Nb on Si films, whether post-deposition annealing or high-temperature deposition, can significantly alter the volume and composition of the Nb/Si interface, with minimal to moderate effects on other film characteristics. To evaluate the impact of Nb silicides and the Nb/Si interface on microwave loss, $\lambda/4$ CPW Nb resonators were fabricated and tested. Microwave measurements of superconducting resonators have been effectively used to examine defects associated with losses, and our resonator design is particularly suitable for interrogating the Nb/Si interface due to its relatively high participation ratio of that interface.[33-35]

Power-dependent measurements of the internal quality factor ($Q_i$) of these resonators were performed (see **Methods**). The microwave loss as a function of the average photon number (*S*-curve) is shown in **Figure S9**. From these measurements, the power-independent quality factor ($Q_{PI}$) and two-level system loss tangent ($F\delta^0_{TLS}$) were extracted (**Figure 5**).[34] To better characterize changes in loss as a function of processing conditions, we performed an analysis of variance (ANOVA). For the two-level system (TLS) loss, the ANOVA showed a significant difference in the means at the $\alpha = 0.05$ level. The post-hoc Tukey test indicated four pairs of significance: control-6 hr anneal ($p < 0.001$), 0.5 hr anneal-6 hr anneal ($p < 0.05$), 3 hr anneal-6 hr anneal ($p <$ 0.001), and 400 °C deposited-6 hr anneal ($p < 0.001$). For the $Q_{PI}$, the result of a Levene’s test indicated a significant inhomogeneity in the variance at the $\alpha = 0.05$ level, so a Welch ANOVA with a Games-Howell post-hoc was performed, which indicated no significant differences in population means. As such, from our statistical analysis, only in the case of the 6 hr anneal treatment do we observe an increase in TLS loss compared to the other conditions, and the various thermal treatments had no observable effect on power-independent loss channels. Additionally, we prepared and measured resonators from a Nb film that was both deposited at 400°C and received a 0.5 hr post-anneal, to further investigate any potential device performance effects that vary between high-temperature deposition and annealing treatments. The results of these devices were consistent with those of both the 0.5 hr annealed condition and the 400 °C deposited condition (**Figure S10**).

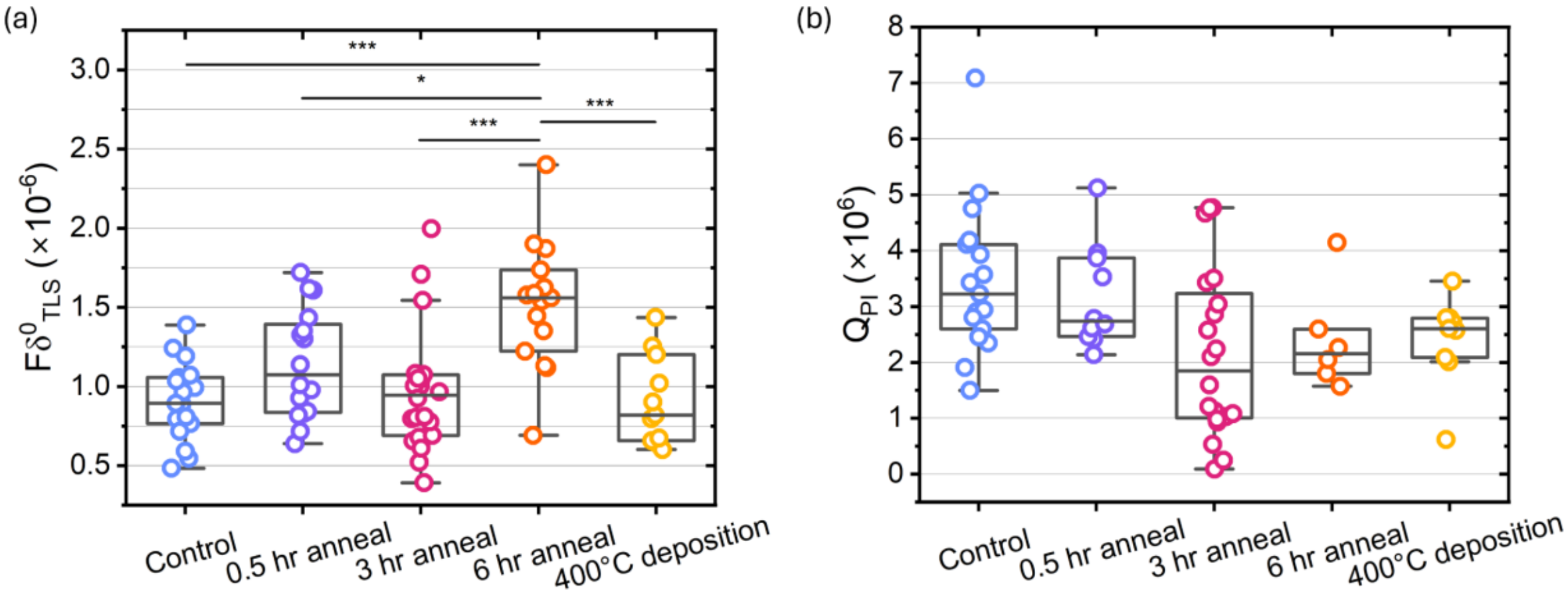

**Figure 5:** Box and whisker plots for (a) two-level system losses ($F\delta^0_{TLS}$) and power-independent quality factors ($Q_{PI}$) measured from CPW Nb resonators for the following conditions: control (blue), 0.5 hr anneal (purple), 3 hr anneal (magenta), 6 hr anneal (orange), and 400ºC deposited (yellow). The box indicates the $25^{th}$ to $75^{th}$ percentiles with the horizontal line indicating the median. Whiskers correspond to the $5^{th}$ and $95^{th}$ percentiles. Statistical significance of $p<0.05$ (*) and $p<0.001$(***) as indicated.

Given the extent to which the Nb/Si interface is altered by either annealing or high-temperature deposition, it is surprising that the performance and loss metrics of these devices, which are particularly sensitive to the MS interface, are largely unaffected. The result that the 6 hr anneal is the only condition that exhibits an increase in TLS loss is especially unexpected, given that the Nb/Si interface appears to change most dramatically between the 0.5 hr and 3 hr anneals and has less observable change between the 3 hr and 6 hr anneals. However, in total, these results suggest that the intermixing and silicide formation typically observed at the Nb/Si interface are not a leading source of microwave loss and, at this time, are not a significant limiting factor in device performance. Furthermore, these results show that high-temperature deposition and modest annealing protocols in UHV can be incorporated into device fabrication processes without concern that increased intermixing or silicide formation at the buried interface will contribute to increased losses.

## Conclusion

In this study, we investigated the formation of niobium silicides at the Nb/Si interface in superconducting thin films and their implications for microwave loss in quantum devices. We characterized the effects of a series of thermal treatments, including post-deposition annealing of Nb on Si films at 400°C for 0.5 hr, 3 hr, and 6 hr in addition to elevated-temperature growth of Nb at 400°C, and compared them with a standard room-temperature growth. Through STEM, we observed progressive Nb-Si intermixing at the buried interface, with the total interfacial region expanding from a few nanometers in the unannealed films to over 30 nm after extended annealing at 400°C. Structural and compositional analysis revealed a bilayer interface consisting of Si-rich and Nb-rich silicide layers whose growth appears driven by opposing diffusion fronts of Nb into Si and Si into Nb. For the 3 hr and 6 hr annealing conditions, the substrate-adjacent silicide layer shows evidence of $NbSi_2$ crystallites, as confirmed by GIXRD, while the Nb-adjacent layer remains amorphous. Despite these significant morphological and compositional changes, the overlying Nb film remained largely unaffected with the exception of some increased surface roughness, which has not resulted in increased surface oxide thickness, as well as some modest strain relaxation and a slight depression in superconducting critical temperature.

Microwave characterization of coplanar waveguide resonators fabricated from these films showed that device losses are largely insensitive to the interfacial silicide formation. Across all conditions explored, power-independent losses remained statistically unchanged, and only the most extended annealing condition (6 hr) led to a statistically measurable increase in two-level system (TLS) loss. These findings indicate that Nb silicide formation at the buried Nb/Si interface is not a dominant source of decoherence in superconducting devices and that moderate thermal treatments in UHV can be employed during processing without compromising performance. Overall, this work elucidates the thermally driven evolution of the Nb/Si interfacial region and demonstrates that silicide formation does not introduce significant microwave loss. These insights provide critical guidance for integrating high-temperature processing steps in Nb-based quantum device fabrication while maintaining high quantum coherence.

## Methods

**Sample preparation:** Nb films were deposited on 10 mm x 10 mm dies cut from double-side polished, intrinsic Si(100) wafers with greater than 10 $k\Omega \cdot cm$ resistivity (Virginia Semiconductor). Prior to deposition, substrates were prepared with an RCA clean that consisted of SC-1 (5:1:1 DI water: ammonium hydroxide: hydrogen peroxide) for 10 min at 80°C, followed by BOE (5:1 ammonium fluoride: hydrofluoric acid) for 2 min, and finally SC-2 (5:1:1 DI water: hydrochloric acid: hydrogen peroxide) for 10 min at 80°C. Immediately prior to deposition, each substrate received another 2 min BOE (5:1) etch, after which loading into the deposition system occurred as quickly as possible to minimize ambient exposure. Nb deposition was performed by DC sputtering utilizing a 99.998% purity 6” Nb target at 400 W and 3 mTorr process pressure. A thickness of 170 ± 5 nm was grown at a nominal rate of 5 Å/s. The base pressure of the deposition system is less than $1 \text{ x } 10^{-9}$ Torr. Substrates were mounted on the carrier with a direct line of sight from the heater to the back side of the substrate, and temperature was monitored by a thermocouple positioned between the heater and carrier. For post-deposition anneals, immediately following deposition, the samples were heated to 400°C and then held at that temperature for the indicated time interval before being ramped back down to room temperature and removed from the deposition system. For the heated depositions, substrates were heated to 400°C and then held at that temperature for 0.5 hr before proceeding with deposition. All ramp rates for heating and cooling were 0.2°C/s.

**Scanning transmission electron microscopy:** Cross-sectional samples for each of the five Nb/Si films were prepared using focused ion beam (FIB) milling with a Thermo Scientific Helios 5 Hydra CX DualBeam Plasma FIB/SEM. Lamellae bulk-outs of approximately 5 μm in width were prepared using a 30 kV $Xe^+$ beam, followed by thinning and polishing down to electron transparency using 8 kV and 5 kV $Xe^+$ beams, respectively. All 5 samples were additionally cleaned using a South Bay Technology PC-2000 Plasma Cleaner with a 75% Ar + 25% $O_2$ mixture at 20-40 W RF power for 15 s at 150 mTorr. Scanning transmission electron microscopy (STEM) experiments were performed using an aberration-corrected JEOL JEM-ARM200CF S/TEM operating at 200 kV with a STEM convergence angle and high-angle annular dark field (HAADF) collection angle of 27 mrad and 90-370 mrad, respectively. HAADF and bright-field (BF) images were simultaneously acquired using JEOL detectors. Energy-dispersive X-ray spectroscopy (EDS) images were collected using two Thermo Fisher silicon-drift detectors (1.7 sr). Data analyses (i.e., metrology, EDS quantification and line profiles, and fast Fourier transforms (FFT)) were performed using the Gatan Microscopy Suite (GMS) software. The error bars in the EDS line profiles represent the overall uncertainty arising from a combination of factors, including beam broadening, interaction volume, sample tilt, and uneven interfaces. Simulated diffraction patterns of $NbSi_2$ for comparison with the FFT were generated using SingleCrystal software from CrystalMaker Software Ltd.

**Time-of-flight secondary ion mass spectrometry:** ToF-SIMS was performed using a dual beam ION TOF M6 instrument. Secondary ions were generated with a $Bi^+$ ion beam produced by a liquid metal ion gun (LMIG) operated at 30 keV with an analysis area of 49 x 49 $\mu m^2$. Concurrently with the LMIG, a Cs ion gun was directed at the sample, operated at 0.5 keV, and with a sputtering area of 200 x 200 $\mu m^2$, in order to sputter the surface to obtain a depth profile. SurfaceLab7 software was used to plot and analyze the SIMS data.

**X-ray diffraction:** Out-of-plane grazing incidence X-ray diffraction (GIXRD) and specular X-ray diffraction (XRD) were performed on the samples using a Rigaku ATX-G X-ray diffractometer with Cu K$\alpha$ radiation ($\lambda$ = 1.5406 Å). For GIXRD, a grazing incidence angle of 3 degrees was used. The reference pattern for Si was PDF 00-005-0565 from Swanson *et al.*; the reference pattern for Nb was PDF 00-034-0370 from Morris *et al.*; the reference pattern for $NbSi_2$ was PDF 01-072-6185 from Tanaka *et al*.[31,36,37]

**Atomic force microscopy:** AFM was performed using an Asylum Cypher AFM equipped with a Si cantilever, operated in tapping mode. Images were collected at a resolution of $512 \times 512$ pixels. Image processing and analysis were performed in Gwyddion.

**Superconducting critical temperature characterization:** Electrical transport measurements were carried out with a Quantum Design Dynacool physical property measurement system (PPMS), in a four-probe geometry. The samples were wire-bonded to the sample puck using a home-built In-Au wire bonder. The critical temperature ($T_c$) was calculated from the intersection of two linear fits at and after the sharp transition.

**Resonator fabrication:** Starting with blanket film samples, S1805 photoresist was spun onto the samples at 5000 rpm and then baked at 110°C for 60 s. The photoresist was then patterned to define coplanar waveguide resonators via exposure with a Heidelberg μPG 501 maskless aligner and developing in AZ917 MIF developer for 40 s, with no agitation. The samples were then etched in a SAMCO 10NR reactive-ion etcher. The RIE process consisted of a 10 s descum step with 20 sccm of $O_2$, a pressure of 10 Pa, and a RF power of 60 W; followed by 111s of etching in $SF_6$ flowing at 30 sccm, at a pressure of 2 Pa, and a RF power of 40 W. The photoresist was then removed by dissolving it in N-methyl-pyrrolidone at 70°C and subsequent rinse with isopropanol and deionized (DI) water. The samples were then coated with S1805 photoresist, spun at 5000 rpm to protect them during dicing. The samples were diced with an Advanced Dicing Technologies 7122 dicing tool. The protective photoresist was then removed by dissolving it in N-methyl-pyrrolidone at 70°C and subsequent rinse with isopropanol and DI water. Prior to wire-bonding, each chip received a 2 min BOE (5:1) etch and DI water rinse. The devices were wire-bonded into custom-designed microwave packages using a Questar Q7800 automatic wedge bonder equipped with Al wire. The devices were then loaded into the dilution refrigerator for measurement. Resonator design consisted of 8 frequency multiplexed hanger resonators on a 7.5 mm chip with a central feedline.

**Microwave characterization of resonators**: The cryogenic measurement setup and procedure were the same as described elsewhere.[38] The samples were cooled to ~10 mK using a dilution refrigerator. They were measured using a vector network analyzer to collect transmission (S21) spectra, which is fit to a model to extract quality factors. A network of filters, attenuators, and amplifiers was used to accurately measure sub-single-photon power levels in the resonators in the 4 GHz to 8 GHz range. Resonator loss characterization was performed by measuring the internal quality factor at varying powers, but fixed temperature, and fitting the results to a two-level-system loss model.[34] At each power, the complex resonator response was analyzed with the diameter correction method from which we extracted the resonance frequency, the coupling and internal quality factors, and the asymmetry due to impedance mismatch.[39,40] Statistical analysis was performed in OriginLab with ANOVA and WelchANOVA packages.

## Acknowledgments

This work was primarily supported by the U.S. Department of Energy, Office of Science, National Quantum Information Science Research Centers, Superconducting Quantum Materials and Systems Center (SQMS) under contract number 89243024CSC000002. Additional support for M.J.W. was provided by the National Science Foundation Graduate Research Fellowship Program under Grant No. DGE-2234667. Any opinions, findings, and conclusions or recommendations expressed here are those of the authors and do not necessarily reflect the views of the National Science Foundation. This work made use of the Northwestern University Jerome B. Cohen X-ray Diffraction Core Facility (RRID:SCR_017866) supported by the MRSEC program of the National Science Foundation (DMR-2308691) at the Materials Research Center of Northwestern University and the Soft and Hybrid Nanotechnology Experimental (SHyNE) Resource (NSF ECCS-2025633). This work made use of the EPIC (RRID: SCR_026361), Keck-II (RRID: SCR_026360), SPID, and NUFAB (RRID:SCR_017779) facilities of the Northwestern University NUANCE Center, which has received support from the IIN and the Northwestern MRSEC program (NSF DMR-2308691). This work made use of the Pritzker Nanofabrication Facility, part of the Pritzker School of Molecular Engineering at the University of Chicago, which receives support from the Soft and Hybrid Nanotechnology Experimental (SHyNE) Resource (NSF ECCS-2025633), a node of the National Science Foundation National Nanotechnology Coordinated Infrastructure program [RRID: SCR_022955]. The microwave loss characterization was conducted with the support of funding through the National Institute of Standards and Technology (NIST). Certain commercial materials and equipment are identified in this paper to foster understanding. Such identification does not imply recommendation or endorsement by NIST, nor does it imply that the materials or equipment identified is necessarily the best available for the purpose. Finally, we thank Trevyn Larson and Paul Dresselhaus for their helpful feedback.

## Conflict of Interests

The authors declare no conflicts of interest.

## Data Availability

The data that support the findings of this study are available from the corresponding author upon reasonable request.

# Supporting Information

## Multimodal Characterization of Interfacial Niobium Silicide in Niobium Superconducting Quantum Devices

Dominic P. Goronzy,[†1] Mitchell J. Walker,[†1] Peter G. Lim,[2] André Vallières,[2,3] David A. Garcia-Wetten,[1] Carlos G. Torres-Castanedo,[1] Celeo D. Matute Diaz,[1] Anthony McFadden,[4] Paul Masih Das,[1] Nikolay Zhelev,[5] Michael J. Bedzyk,[1,6] Jens Koch,[6,7] Vinayak P. Dravid,[1,8] and Mark C. Hersam [1,9,10,*]

*[1]Department of Materials Science and Engineering, Northwestern University, Evanston, IL 60208, USA*

*[2]Applied Physics Graduate Program, Northwestern University, Evanston, IL 60208, USA*

*[3]Fermi National Accelerator Laboratory, Batavia, IL 60510, USA*

*[4]National Institute of Standards and Technology, Boulder, CO 80305, USA*

*[5]Materials Science Institute, University of Oregon, Eugene, OR 97401, USA*

*[6]Department of Physics and Astronomy, Northwestern University, Evanston, IL 60208, USA*

*[7]Center for Applied Physics and Superconducting Technologies, Northwestern University, Evanston, IL 60208, USA*

*[8]Northwestern University Atomic and Nanoscale Characterization Experimental Center (NUANCE), Northwestern University, Evanston, IL 60208, USA*

*[9]Department of Chemistry, Northwestern University, Evanston, IL 60208, USA*

*[10]Department of Electrical and Computer Engineering, Northwestern University, Evanston, IL 60208, USA*

*†Contributed equally*

**Corresponding author: M.C.H. (m-hersam@northwestern.edu)*

| Sample | $Nb_aO_b$ (nm) | Nb (nm) | Top $Nb_zSi_w$ (nm) | Bottom $Nb_xSi_y$ (nm) | Total (nm) |
| --- | --- | --- | --- | --- | --- |
| Control | 3 | 163 | N/A | 2 | 168 |
| 0.5 hr | 3.5 | 161.5 | 3 | 4 | 172 |
| 3 hr | 4 | 151 | 7 | 26 | 188 |
| 6 hr | 2.4 | 152.6 | 7 | 30 | 192 |
| 400ºC deposition | 2.3 | 161.7 | 5 | 5 | 174 |

**Table S1:** Thickness measurements extracted from STEM images for the top surface oxide, the metal Nb film, the silicide layers at the substrate interface, and the total thickness from substrate to top surface. All values have an uncertainty of +/- 1 nm.

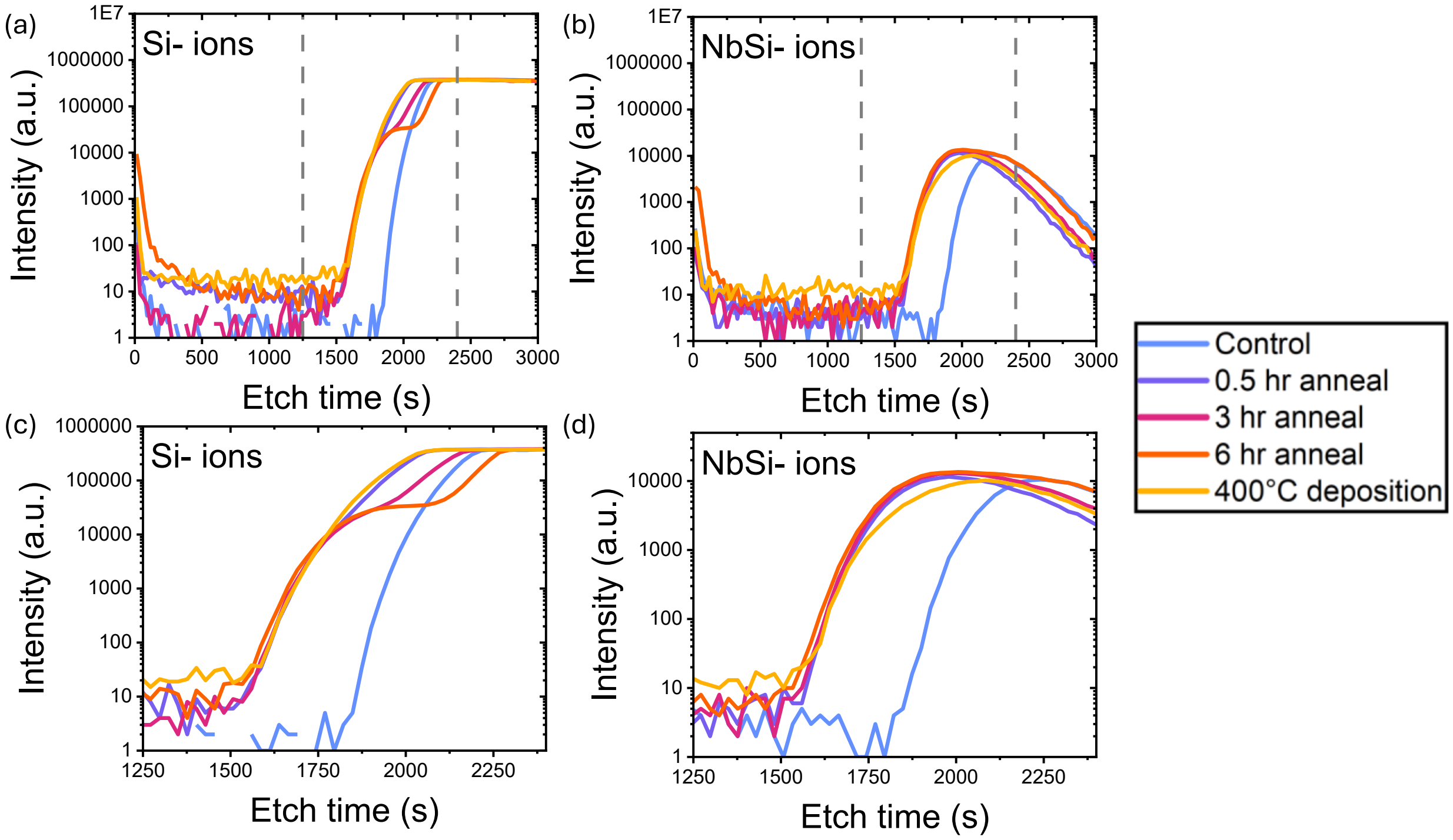

**Figure S1:** Secondary ion mass spectrometry depth profiles over the full film thickness for (a) Si- and (b) NbSi- ions. (c-d) Expanded view of the region in the depth profile indicated by the vertical dashed lines for each ion respectively, highlighting the Nb/Si interface of the samples. The legend applies to all panels.

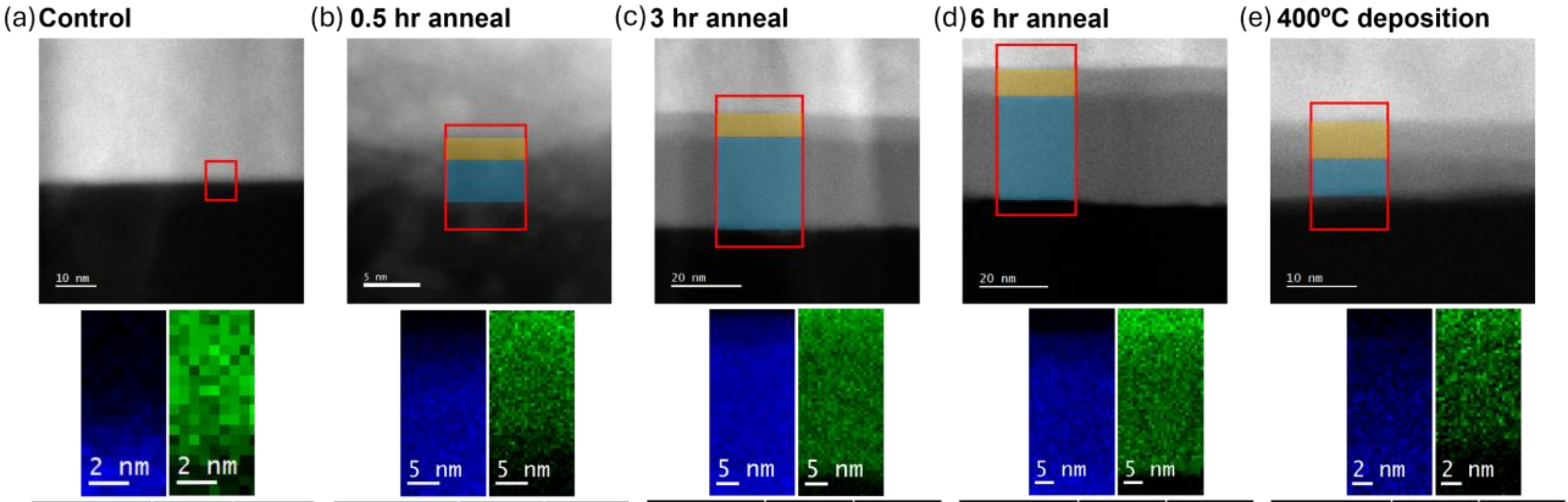

| Avg. at. % | Nb | Si |
| --- | --- | --- |
| | 55 ± 2 | 45 ± 2 |

| Avg. at. % | Nb | Si |
| --- | --- | --- |
| Top | 32 ± 14 | 68 ± 14 |
| Bottom | 14 ± 3 | 86 ± 3 |

| Avg. at. % | Nb | Si |
| --- | --- | --- |
| Top | 32 ± 16 | 68 ± 16 |
| Bottom | 12 ± 2 | 88 ± 2 |

| Avg. at. % | Nb | Si |
| --- | --- | --- |
| Top | 32 ± 18 | 68 ± 18 |
| Bottom | 18 ± 3 | 82 ± 3 |

| Avg. at. % | Nb | Si |
| --- | --- | --- |
| Top | 53 ± 11 | 47 ± 11 |
| Bottom | 32 ± 5 | 68 ± 5 |

**Figure S2:** (Top) Scanning transmission electron microscopy images shown in Figure 1 with red boxes highlighting the area of the image used for EDS mapping shown in Figure 2 and reproduced here (middle). (Bottom) Tables providing the average atomic percent concentration of Nb and Si across each layer at the substrate interface for: (a) control condition, (b) 0.5 hr anneal condition, (c) 3 hr anneal condition, (d) 6 hr anneal condition, and (e) the 400ºC deposited condition. Uncertainties are the standard deviation for each region.

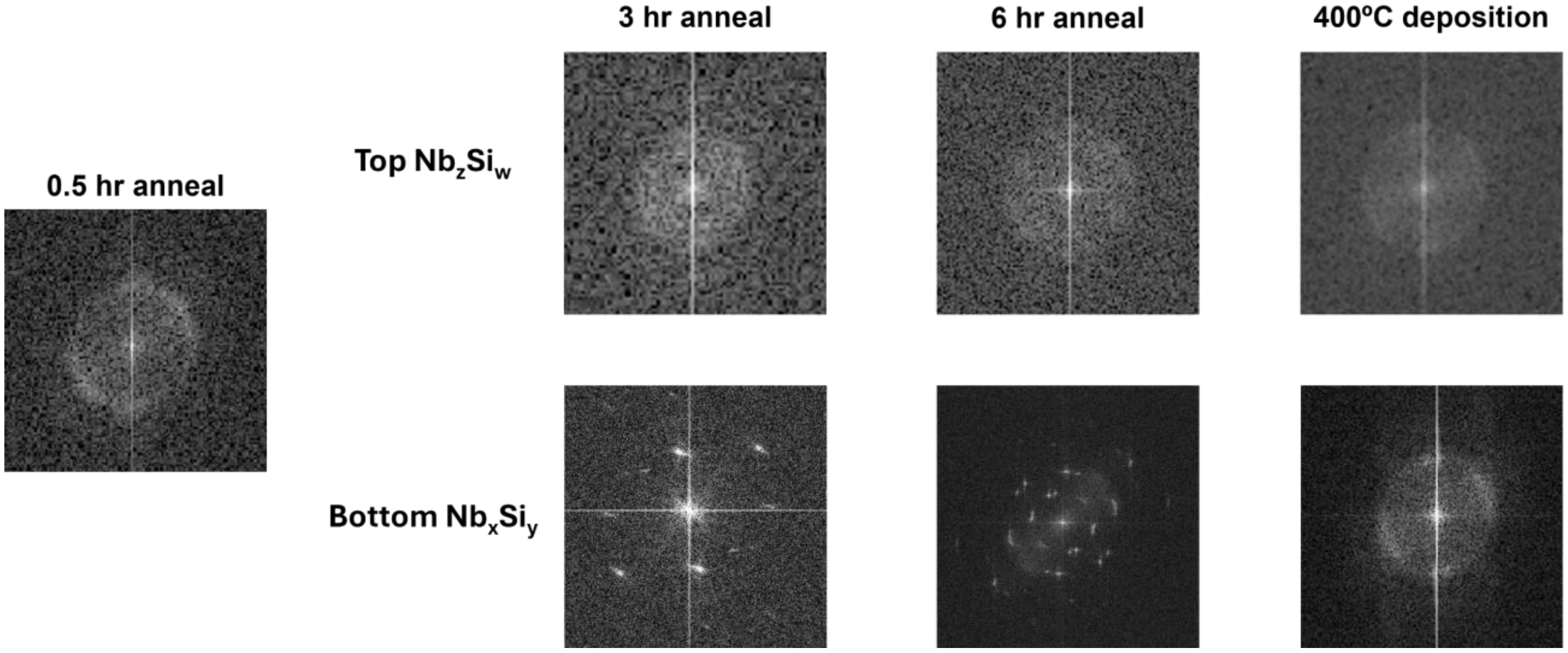

**Figure S3:** Fast Fourier transform (FFT) patterns of scanning transmission electron microscopy images for all silicide layers of the temperature treated sample conditions. For the 0.5 hr annealed sample, the two silicide layers are too thin to obtain an isolated FFT pattern from each layer, so a pattern is shown for the combined layers.

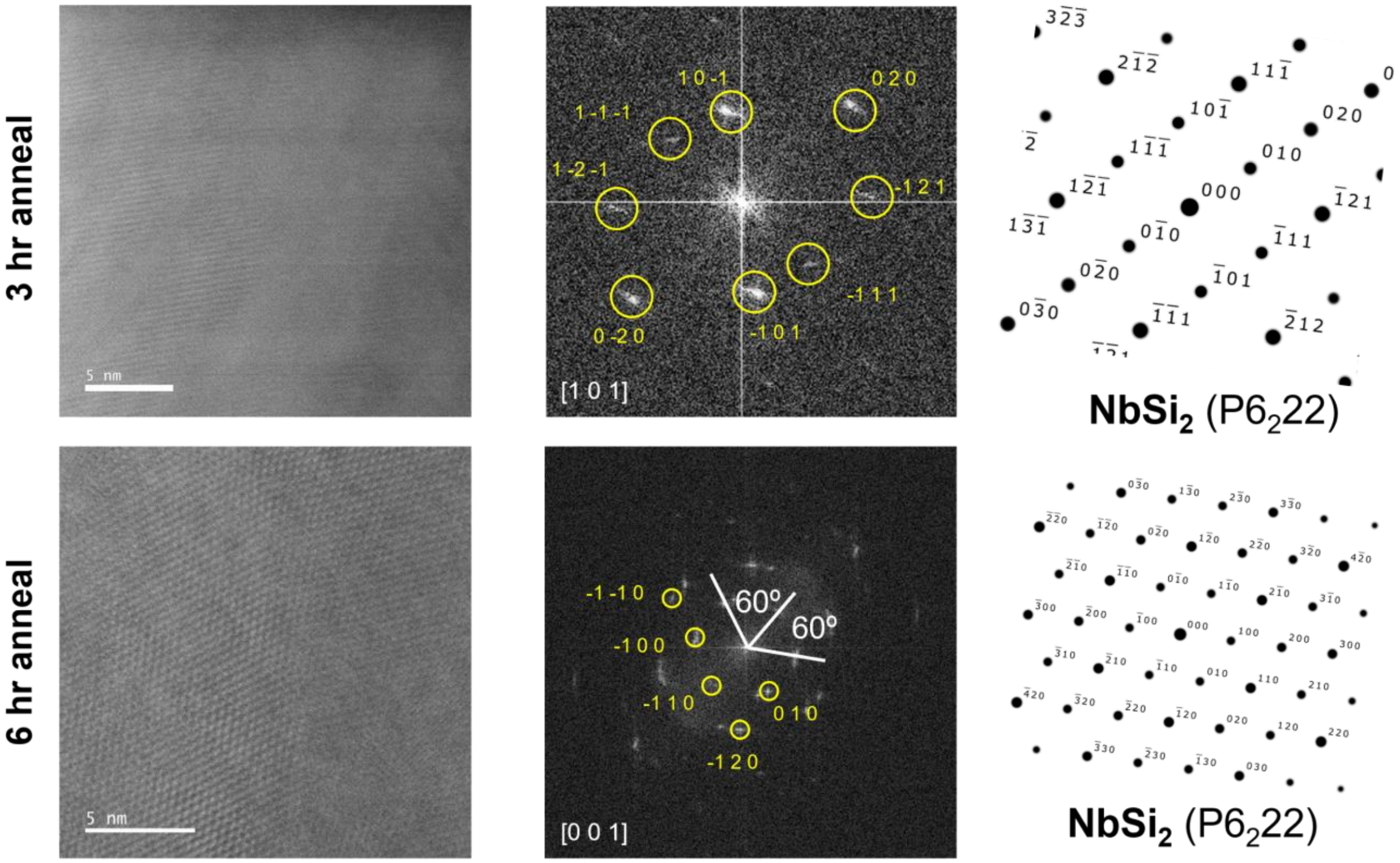

**Figure S4:** Scanning transmission electron microscopy images of the bottom silicide layers of the 3 hr and 6 hr anneal conditions with respective Fast Fourier transform patterns. Both bottom silicides are indexed to be $NbSi_2$ according to TEM along different zone axes.

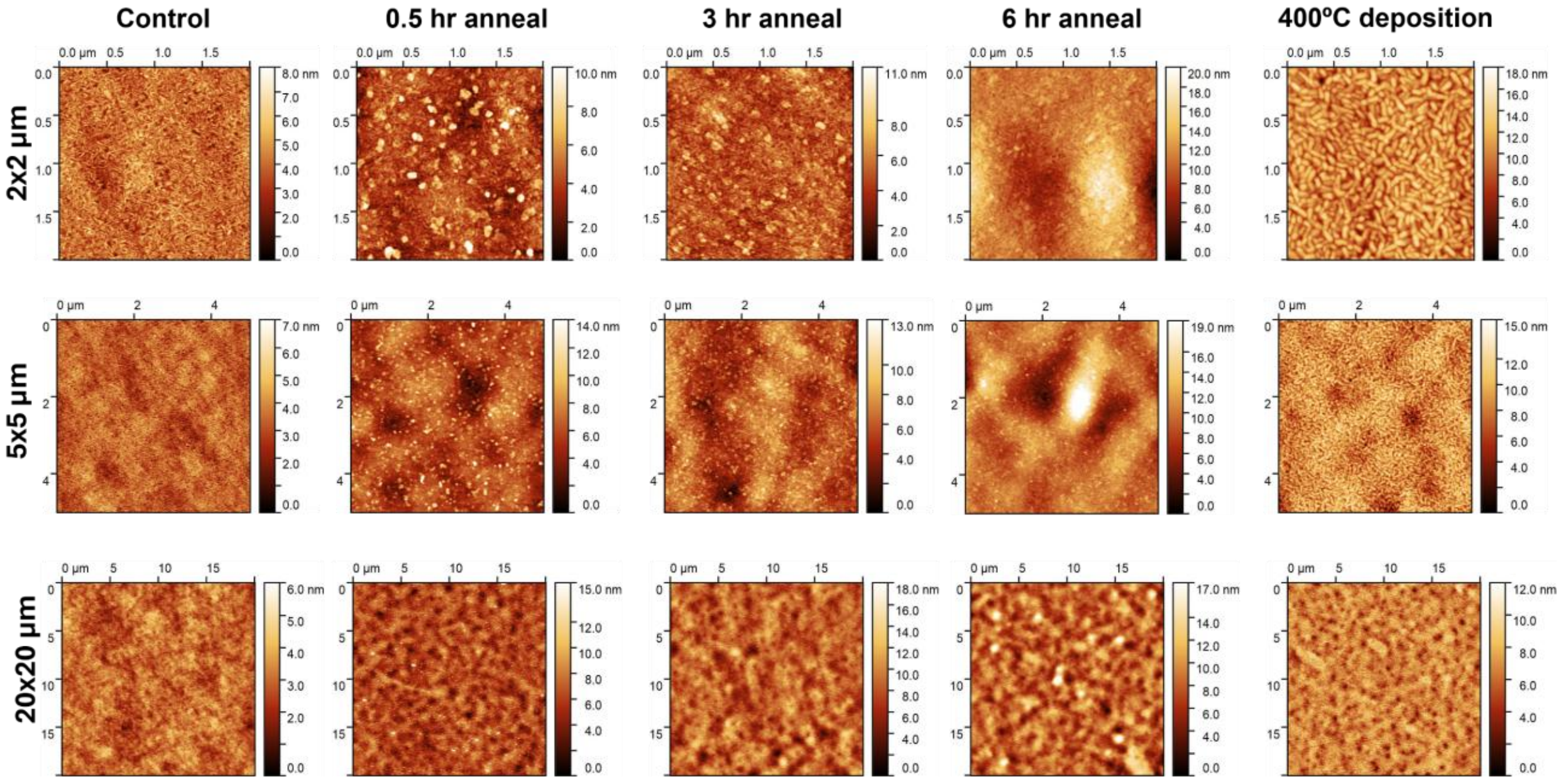

**Figure S5:** Atomic force microscopy images for the five sample conditions with 2 x 2 $\mu m^2$, 5 x 5 $\mu m^2$, and 20 x 20 $\mu m^2$ scan areas.

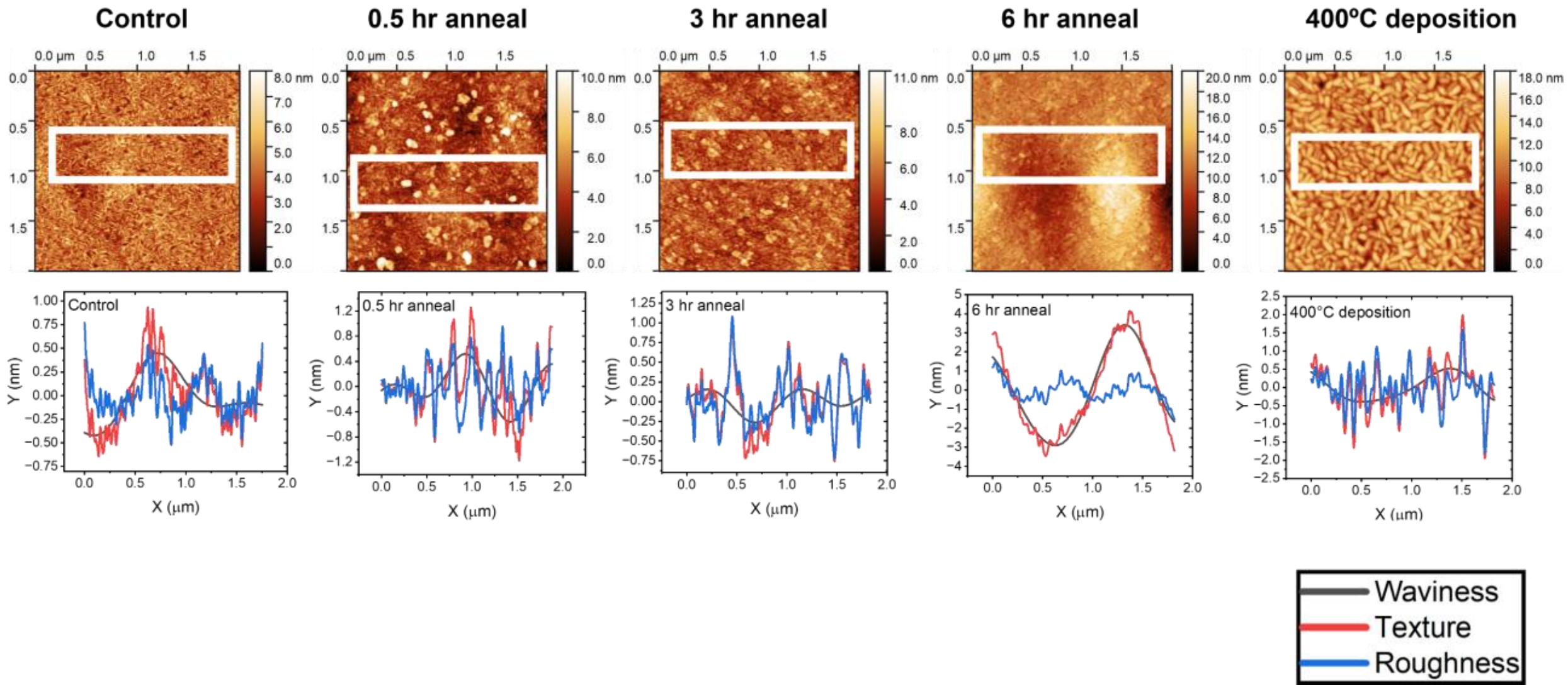

**Figure S6:** Atomic force microscopy images for the five sample conditions with waviness (gray), texture (red), and roughness (blue) profiles below each image. These profiles are extracted from the area highlighted in the white box for each sample. The white box corresponds to a thickness of 128 pixels.

| Sample | 20x20 μm scan RMS roughness (nm) | 5x5 μm scan RMS roughness (nm) | 2x2 μm scan RMS roughness (nm) | 2x2 μm scan RMS waviness (nm) |
| --- | --- | --- | --- | --- |
| Control | 0.611 | 0.690 | 0.826 | 0.257 |
| 0.5 hr anneal | 1.618 | 1.677 | 1.471 | 0.297 |
| 3 hr anneal | 1.895 | 1.585 | 1.134 | 0.129 |
| 6 hr anneal | 2.215 | 2.648 | 2.589 | 2.040 |
| 400ºC deposition | 1.317 | 1.802 | 1.928 | 0.307 |

**Table S2:** Extracted RMS roughness and RMS waviness values from the analysis shown in Figure S6 for all five sample conditions with varying scan area sizes.

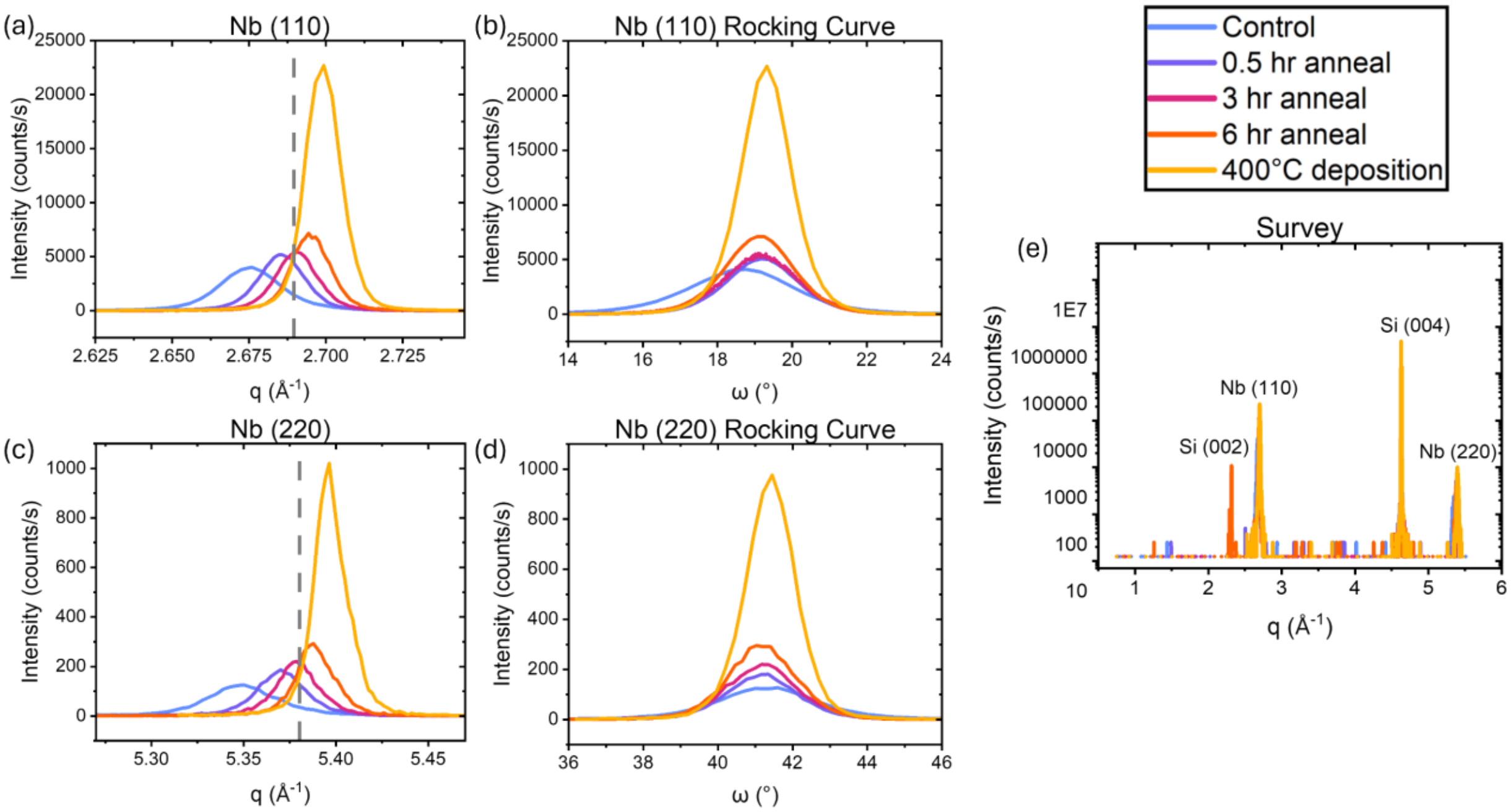

**Figure S7:** (a) Specular X-ray diffraction pattern and (b) rocking curve scan of the Nb(110) peak for all five sample conditions. (c-d) Respective scans for the Nb(220) peak. Gray vertical dashed line corresponds to the lattice constant of bulk Nb. (e) Specular X-ray diffraction survey scan for all five conditions. The Si(002) forbidden reflection is a result of the Si substrate edge. The legend applies to all panels.

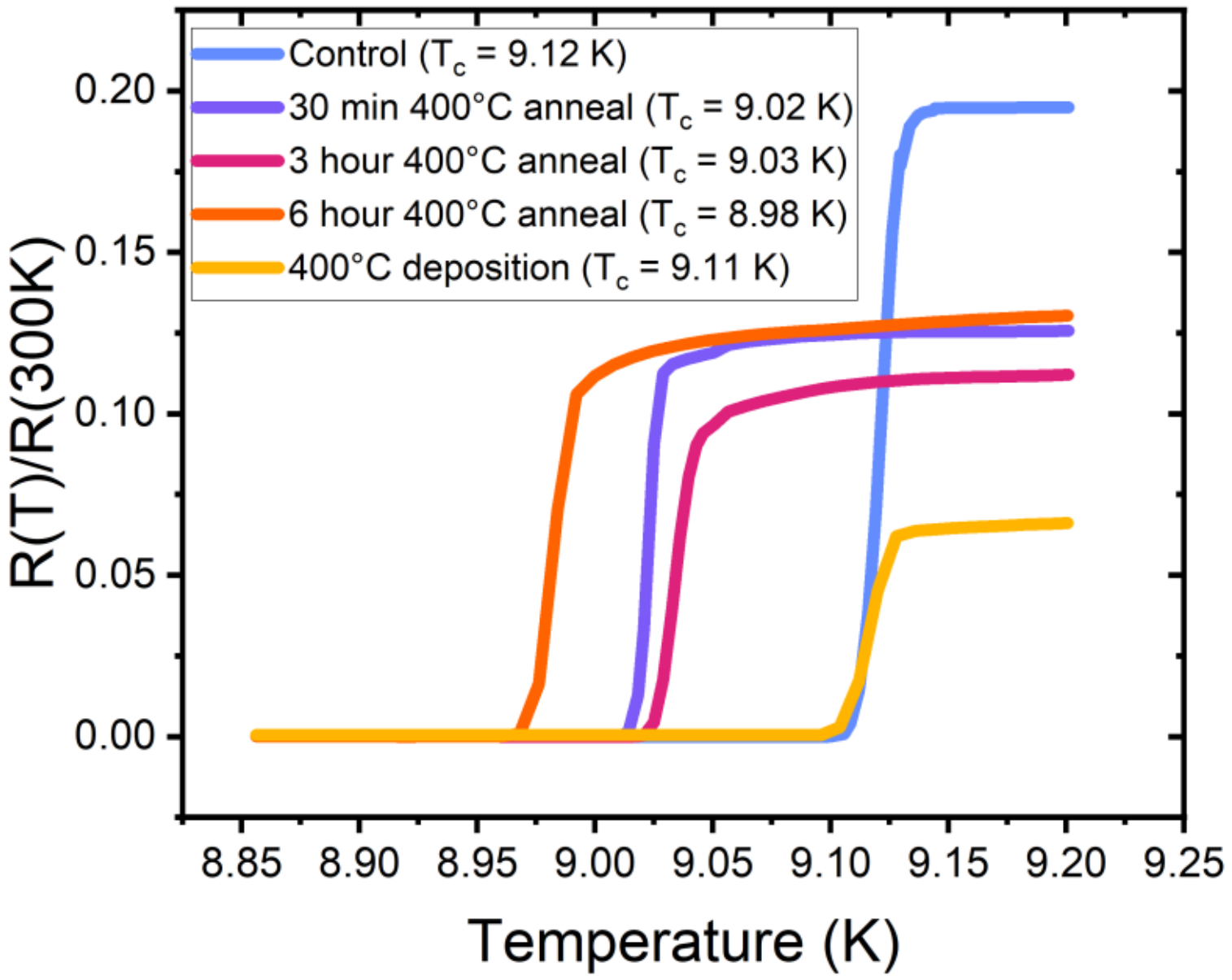

**Figure S8:** Superconducting critical temperature measurements for all five sample conditions. The inset legend shows the extracted superconducting critical temperature for each film.

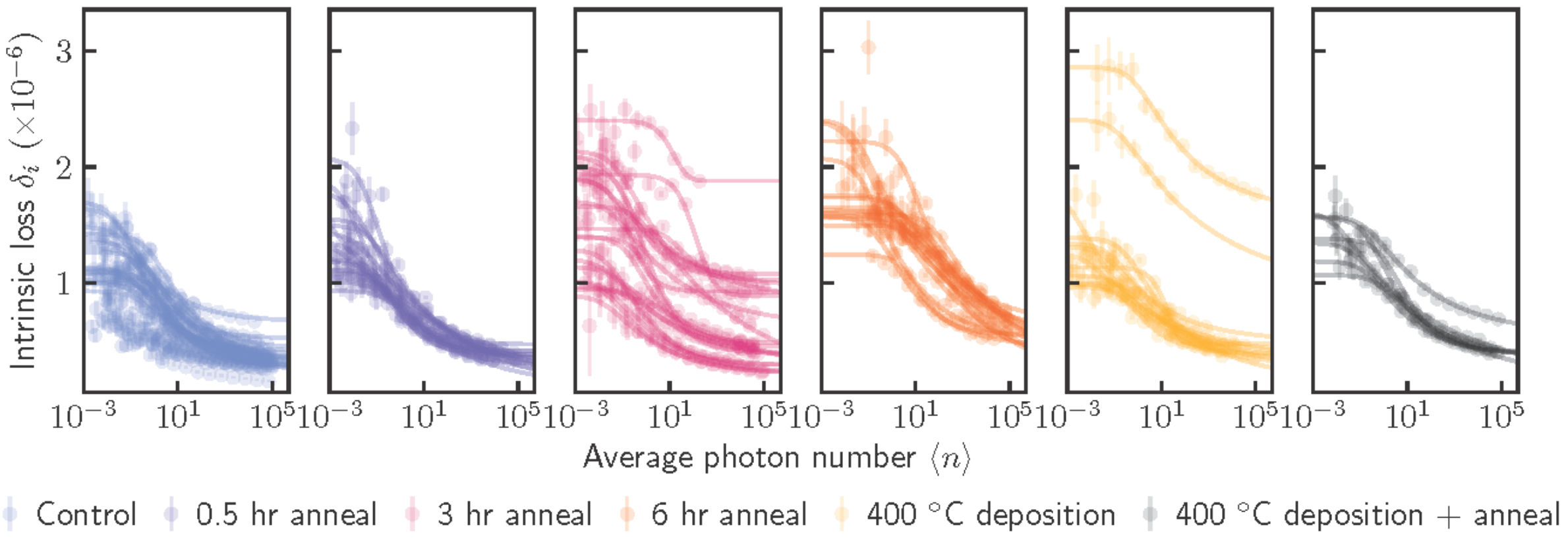

**Figure S9:** Dielectric loss as a function of the number of photons for Nb resonators fabricated from the following samples: control (blue), 0.5 hr anneal (purple), 3 hr anneal (magenta), 6 hr anneal (orange), 400ºC deposited (yellow), and 400ºC deposited plus a 0.5 hr anneal (black).

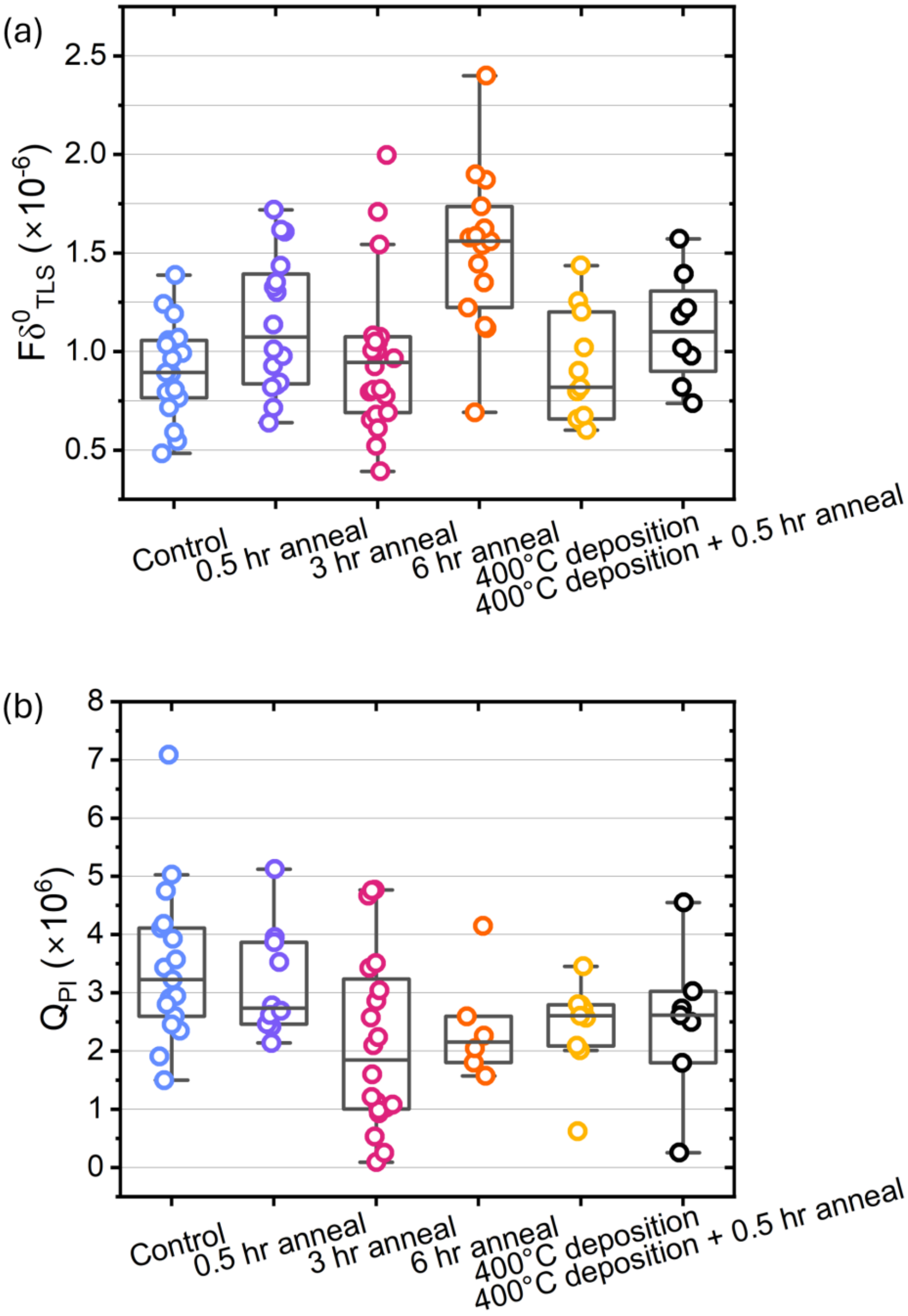

**Figure S10:** Box and whisker plots for (a) two-level systems losses ($F\delta^0_{TLS}$) and high-power quality factors (QPI) measured from Nb resonators fabricated from the following samples: control (blue), 0.5 hr anneal (purple), 3 hr anneal (magenta), 6 hr anneal (orange), 400ºC deposited (yellow), and 400ºC deposited plus a 0.5 hr anneal (black). The box corresponds to the $25^{th}$ to $75^{th}$ percentiles with the horizontal line indicating the median. The whiskers correspond to the $5^{th}$ and $95^{th}$ percentiles.